\documentclass[conference]{IEEEtran}
\usepackage{biblatex}
\usepackage{fancyvrb}
\usepackage{comment}
\usepackage{graphicx} 
\usepackage{listings}
\usepackage{amssymb, amsmath, amsthm}
\theoremstyle{definition}

\newtheorem{defn}{Definition}
\newtheorem{rmk}{Remark}
\usepackage[]{algorithm,algpseudocode}
\usepackage{cuted}
\algnewcommand{\algorithmicforeach}{\textbf{for each}}
\algdef{SE}[FOR]{ForEach}{EndForEach}[1]
  {\algorithmicforeach\ #1\ \algorithmicdo}
  {\algorithmicend\ \algorithmicforeach}
\title{A Dynamic Programming Approach for Efficient Shared-Memory Parallel Scheduling}
\author{
    \IEEEauthorblockN{Claude Tadonki}
    \IEEEauthorblockA{\IEEEauthorrefmark{1}Centre de Recherche en Informatique, Mines Paris - PSL, France.
    \\claude.tadonki@minesparis.psl.eu}
}
\date{April 2025}

\begin{document}
\maketitle
\begin{abstract}
    Shared-memory parallelism, enabled by multi-core and many-core processors, is a cornerstone of CPU-based high-performance computing (HPC) and serves as the foundational building block of distributed-memory parallel execution on modern HPC clusters. As processor architectures have evolved from early multi-core designs to dense many-core systems integrating dozens or hundreds of cores per node, the exacerbated overhead due to several factors such as \emph{memory bottlenecks} and \emph{parallel execution management} makes scalable implementation increasingly challenging. Typical scalability curves exhibit  an increasing speedup up to a {\em threshold}, beyond which overheads cause performance to plateau or degrade. This phenomenon applies even with the best parallel implementation, which does not detract from its merit. Rather than indicating an implementation flaw, this limit represents a critical operational parameter that must be accounted for to prevent over-provisioning CPU-cores. Indeed, allocating resources beyond the optimal threshold incurs a twofold penalty: it can degrade the section-level execution time while tying up surplus cores that could otherwise be allocated to concurrent sections for a wider parallelism. Combined, these two effects can potentially reduce overall program efficiency. In this paper, we address this challenge by proposing a \emph{dynamic programming} algorithm to compute an \emph{efficient shared-memory parallel schedule} from a program's workflow graph and the scalability threshold of each computational section. Finally, we evaluate our approach, analyze the experimental performance results, and provide practical scheduling recommendations across diverse application--architecture scenarios.
\end{abstract}
\section{Introduction}
The advent of multi-core processors marked a decisive turning point in the evolution of parallel computing, shifting the primary driver of peak processor performance from the clock frequency of a single core to the aggregate throughput of multiple on-chip cores. As processor architectures have progressed from early multi-core designs to dense many-core systems integrating dozens or hundreds of cores per node, the underlying memory subsystem has grown substantially more complex, characterized by deep, multi-level cache hierarchies and Non-Uniform Memory Access (NUMA) topologies. Table \ref{tab:manycore} lists five of the major manycore processors (The Cerebras Wafer-Scale Engine 3 (WSE-3) is excluded because it does not strictly follow the shared-memory paradigm \cite{swkokkos_sunwaypro}).
\begin{table}[htbp]
\centering
\caption{Five major many-core processors based on  physical core count}
\label{tab:manycore}
\vspace{0.5em}
\begin{tabular}{@{} l r r l @{}}
\hline
\textbf{Processor} & \textbf{\#Cores} & \textbf{\#Threads} & \textbf{Architecture / ISA} \\
\hline
Sunway SW26010 Pro & 390 & 390 & Sunway 64-bit RISC \\
    Intel Xeon 6990E+ & 288 & 288 & x86-64 \\
    Intel Xeon 6780E & 288 & 288 & x86-64 \\
AMD EPYC 9996  & 256 & 512 & x86-64 \\
AmpereOne MX & 256 & 256 & ARMv8.6+ \\
\hline
\end{tabular}
\end{table}

\begin{figure}[ht]
    \centering
    \includegraphics[width=0.8\linewidth]{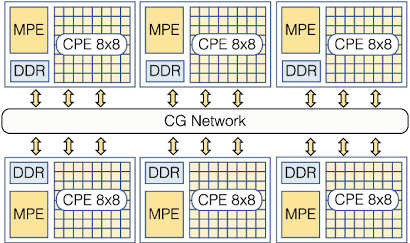}
    \caption{Memory diagram of the Sunway SW26010 Pro}
    \label{fig:sunwaypro}
\end{figure}

Because memory bandwidth and interconnect latency have failed to scale proportionally with compute density, parallel workloads routinely encounter severe intra-node scalability bottlenecks driven by cache coherence traffic, memory bus contention, and remote NUMA access penalties. Let us consider the case of the Sunway SW26010 processor, whose memory diagram is depicted in Figure \ref{fig:sunwaypro} \cite{swsph_sunwaypro}. All cores share a single physical address space, but unlike conventional cache-coherent processors (i.e, x86 or Arm), they lack hardware cache coherence and rely primarily on software-managed scratchpad memory and explicit data transfers. This specific architectural characteristic is a potential source of additional memory traffic overhead alongside conventional bottlenecks.

Another notable memory organization with a particularly impactful overhead is the NUMA architecture, whose number of nodes can be extended via multi-socket configurations. Table \ref{tab:numa_manycore_processors} provides the cores and NUMA counts for 4 selected processors.
\begin{table}[htbp]
  \centering
  \caption{Four manycore processors.}
  \label{tab:numa_manycore_processors}
  \begin{tabular}{lrr}
    \hline
    \textbf{Processor} & \textbf{\#cores/Node}\textsuperscript{a} & \textbf{\#Node/Socket}\textsuperscript{b} \\
    \hline
    AMD EPYC 9965  & 192 & 4 \\
    AMD EPYC 9654  & 96 & 4 \\
    Sunway SW26010 Pro & 390 & 6 \\
    Intel Xeon Platinum 8490H  & 60 & 4 \\
    \hline
  \end{tabular}
  
  \vspace{0.5em}
  \textsuperscript{a}Maximum number of cores per NUMA node.\\
  \textsuperscript{b}Maximum number of NUMA nodes per socket.\\
\end{table}

Within the prevailing paradigm of large-scale HPC, which relies on hierarchical hybrid parallelism that combines distributed-memory orchestration   with node-level shared-memory execution, designing efficient shared-memory parallel implementations is essential. Because of this correlation, node-level inefficiency inevitably propagates upward and constrain overall performance at extreme scale. In addition, for a fixed {\em time-to-solution} budget, higher node-level efficiency reduces the number of compute nodes required.


Shared-Memory parallelism remains an active topic that is subject to substantial scientific and technical efforts. As previously noted, it serves as the basic building block of CPU-based  parallel implementations on standard HPC clusters (alongside SIMD vectorization and the complementary use of accelerators). Existing contributions on shared-memory parallelism span {\em scientific papers}, {\em programming frameworks} and {\em specialized tools}, each focusing on a specific aspect related to performance, programmability, and resilience. Regarding {\em performance}, studies in the literature investigate the following aspects.

{\bf Scalability:} Early manycore studies showed that {\em lock contention, cache coherency}, {\em shared-bus saturation} and {\em load imbalance} severely degrade intra-node scaling as core counts grow \cite{boydwickizer2010analysis}. Subsequent work quantified {\em synchronization and coherence} overheads across multi-socket architectures \cite{david2013everything} and formalized the scalable commutativity rule, proving that commutativity enables {\em conflict-free cache/memory operations} for better scalability on multicore hardware \cite{clements2013scalable}. Eliminating interconnect polling traffic and wasted retry cycles in manycore synchronization is investigated by Riedel et al. \cite{Riedel2024}. Dice \& Kogan \cite{Dice2021} study a context-free FIFO mutual exclusion lock that maintains nearly constant per-thread overhead. Orenes-Vera et al. \cite{OrenesVera2023} investigate replacing contended atomic read-modify-write instructions with asynchronous, hardware-supported reduction trees.

{\bf NUMA-aware design:} On Non-Uniform Memory Access (NUMA) platforms, remote socket hops and interconnect congestion can outweigh raw compute gains. Researchers addressed these bottlenecks through {\em hardware-topology abstraction frameworks} such as hwloc \cite{broquedis2010hwloc} or libnuma \cite{kleen2005numa}, {\em traffic-aware page placement and replication policies} \cite{dashti2013traffic}, and {\em affinity-driven thread and data mapping strategies} that co-locate threads with local memory \cite{diener2016affinity, tado_hpcs}. Cho \& Daglis \cite{Cho2024} study {\em placement and dynamic management of vagabond shared pages} on large multi-socket NUMA systems through the so-called StarNUMA. 

{\bf Efficient shared-memory implementation of specific applications:} Tailoring algorithms to cache and memory hierarchies allows single-node implementations to rival distributed clusters across key scientific workloads. Notable examples include cache- and NUMA-blocked sparse matrix–vector multiplication \cite{williams2009optimization}, a lightweight graph processing framework for sahred-memory (Ligra) \cite{shun2013ligra}, NUMA-aware data partitioning and task allocation for Harris corner detection \cite{tadonki_harris} and Latice Quantum ChromoDynamics (LQCD) \cite{tado_hpcs}, multi-level cache-partitioned dense matrix multiplication engineered for high core counts \cite{smith2014anatomy}, contention-aware shared-memory DNN inference \cite{Dagli2023}, computation of topological extremum graphs (TACHYON) \cite{Ande2023}, and discrete-event simulation (PARSIR) \cite{Quaglia2024}. 

{\bf OpenMP-based techniques for better scalability:} To scale OpenMP beyond rigid fork–join barriers on modern manycore nodes, researchers introduced irregular tasking models that expose dynamic concurrency \cite{ayguade2009design}. Further runtime enhancements integrate hierarchical thread-to-NUMA binding, as in ForestGOMP \cite{broquedis2010forestgomp}, alongside locality-aware work-stealing schedulers that minimize cross-socket data movement \cite{olivier2012openmp}. A generic methodology for a scalable  OpenMP implementation of greedy algorithms and dynamic programming is provided by Tadonki \cite{tado_dp}. Yu et al. \cite{Yu2023} pre-record and replay OpenMP task dependency graphs in order to reduce the run-time overheads associated with tasks management such as dynamic task-creation and  dependency-resolution contention. Álvarez et al. \cite{Alvarez2021} replaces centralized task-dependency locks in OpenMP-style task-based runtimes with delegation-based and lock-free synchronization.

In this paper, we focus on optimizing the \emph{parallel efficiency} of a multithreaded implementation. We model the entire application as a directed acyclic graph (DAG) of its computational atomic tasks (denoted by \emph{sections}). The, based on that DAG and associated performance-related data, we  apply a {\em dynamic programming} procedure to design a work-efficient parallel schedule. Although we use OpenMP to illustrate the implementation of our approach, given its status as the de facto standard for shared-memory parallel programming, our methodology can be realized using any other multithreaded programming framework or API.  

The remainder of the paper is organized as follows. The next section lays the foundation of our approach, and Section~\ref{context} formulates the scheduling problem addressed in this work. Section~\ref{modeling} then presents our modeling of the problem. Section~\ref{alg_sched} details our dynamic programming procedure, its evaluation, and key technical observations. Section~\ref{implementation} demonstrates how to implement the resulting schedules using OpenMP and Pthreads. Finally, Section~\ref{conclusion} concludes the paper.

\section{Context and Motivation}\label{context}
\begin{figure}[ht]
    \centering
    \includegraphics[width=0.4\linewidth]{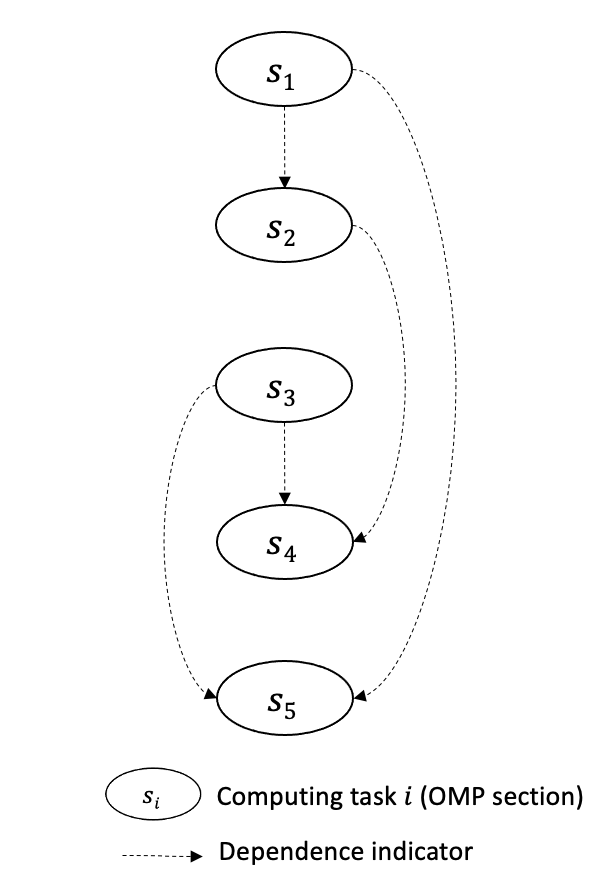}
    \caption{Basic DAG corresponding to an ordinary OpenMP program}
    \label{fig:basic_dag}
\end{figure}

A typical OpenMP program consists of \emph{computational sections} that are scheduled and executed according to a specific parallel profile. \\
\textbf{Note:} We use the term \emph{section} to align with OpenMP terminology and because it serves as the atomic building block of our scheduling approach. Strictly speaking, however, each section represents a \emph{computational task}.\\
Consider Figure~\ref{fig:basic_dag} as an illustration. 

\begin{figure}[ht]
    \centering
    \includegraphics[width=0.8\linewidth]{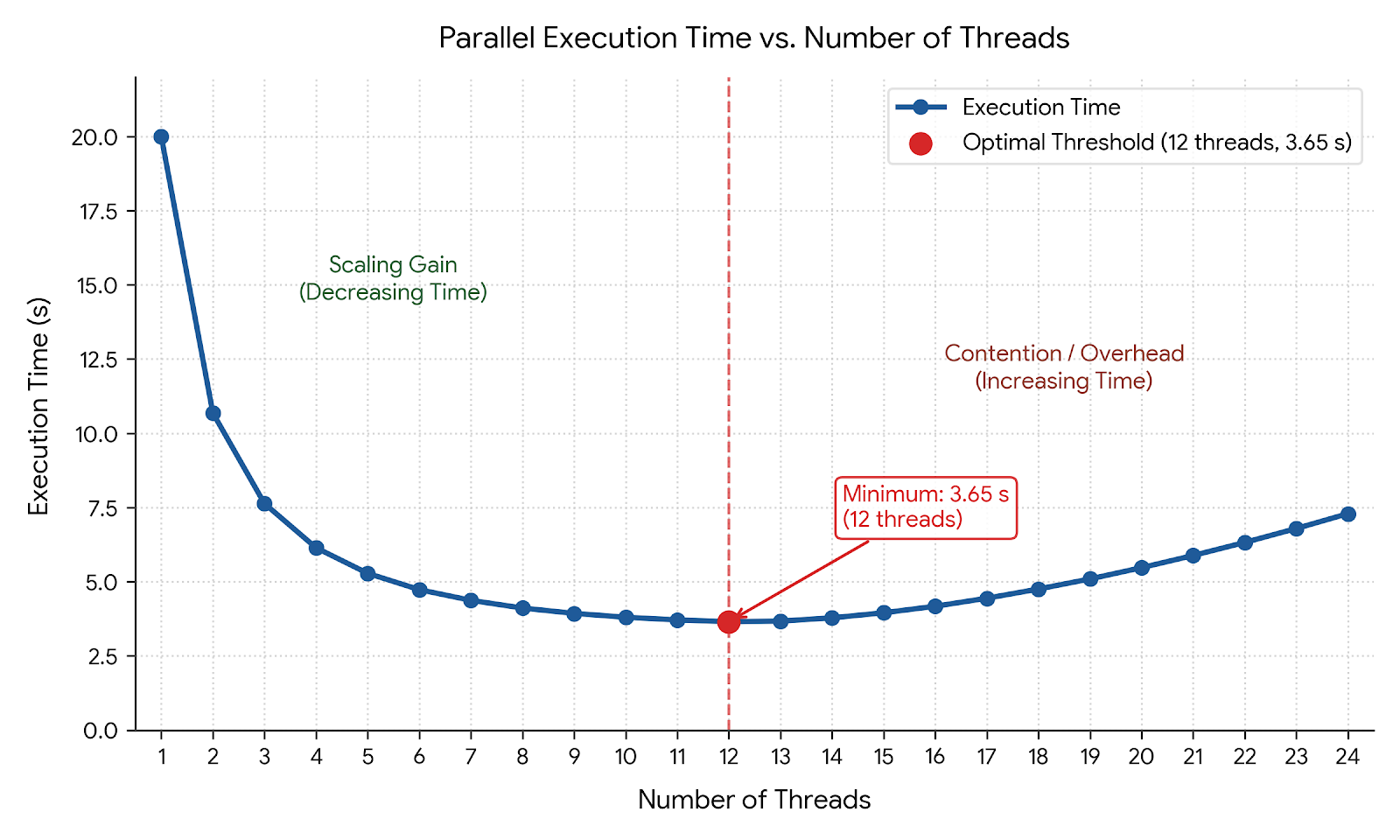}
    \caption{Typical plot of parallel time vs. thread count}
    \label{fig:basic_parabola}
\end{figure}

Common scheduling profiles for the DAG of Figure~\ref{fig:basic_dag} include the following two ones, where the symbol $\rightarrow$ denotes an operational dependence, which implies a global synchronization barrier: 
\begin{itemize}
    \item conservative: $\{ s_1\}$ $\rightarrow$ $\{ s_2\}$ $\rightarrow$ $\{ s_3\}$ $\rightarrow$ $\{ s_4\}$ $\rightarrow$ $\{ s_5\}$
    \item relaxed: $\{ s_1\}$ $\rightarrow$ $\{ s_2, s_3\}$ $\rightarrow$ $\{ s_4, s_5\}$
\end{itemize}
Another valid parallel scheduling is  $\{ s_1, s_3\}$ $\rightarrow$ $\{ s_2, s_5\}$ $\rightarrow$ $\{ s_4\}$. Without the dependence $s_2\rightarrow s_4$, the most parallel scheduling would be $\{ s_1, s_3\}$ $\rightarrow$ $\{ s_2, s_4, s_5\}$. Given a multicore processor with a one-to-one mapping between threads and CPU cores, minimizing execution time requires identifying the optimal parallel runtime profile. In practice, parallel execution time exhibits a parabolic trend with respect to thread count: increasing the number of threads initially reduces execution time until a threshold is reached, after which overhead causes performance to plateau or degrade (see Figure \ref{fig:basic_parabola}).
\begin{rmk}\label{rmk_alt}
Consider two completely independent sections $s_1$ and $s_2$ (which can therefore execute in parallel) and $p$ active threads. Compared to the conservative schedule $(s_1, p) \rightarrow (s_2, p)$, a concurrent schedule $(s_1, p_1) \parallel (s_2, p_2)$ with $p_1 + p_2 \leq p$ may achieve a shorter execution time.
\end{rmk}

On a multicore processor, the parabolic trend of parallel execution time can be attributed to several factors:
\begin{itemize}
    \item Amdahl's law;
    \item internal computational dependencies;
    \item memory contention and bus/interconnect saturation;
    \item non-uniform memory access (NUMA) effects;
    \item parallelization overhead (thread management and synchronization).
\end{itemize}
The performance-related fact stated in Remark~\ref{rmk_alt} stems from the interplay between these scalability bottlenecks and the improved exploitation of task-level independence to increase concurrency.
\section{Modeling and reference formulation}\label{modeling}
Given two computational sections $s_1$ and $s_2$, $s_1 \rightarrow s_2$ denotes that $s_1$ must be completed before $s_2$ begins, whereas $s_1 \parallel s_2$ indicates that $s_1$ and $s_2$ may be launched simultaneously and run independently/concurrently. This specification applies as such with single {\em computational sections} (henceforth {\em sections}) and is extended to groups of sections as follows:
\begin{defn}
    Given two blocks of sections $U$ and $V$, 
    \begin{align}
         U\rightarrow V &\equiv \exists (s_i,s_j)\in P\times Q: s_1 \rightarrow s_2 \\
         U\parallel V &\equiv \nexists (s_i,s_j)\in P\times Q: s_1 \rightarrow s_2 
    \end{align}
\end{defn}
Thus, the term {\em task} denotes either a {\em single section} or a {\em set of sections} with a scheduling specification between $\rightarrow$ and $\parallel$. Under the $\parallel$ profile, we assume no start-up latency for any of the tasks, meaning they all start at the same time. 
If $\tau(s)$ denotes the execution time of a section $s$, then we have
    \begin{align}
     \label{tau_1}    \tau(s_1\rightarrow s_2) &=  \tau(s_1)+\tau(s_2)\\
     \label{tau_2}      \tau(s_1\parallel s_2) &=  max(\tau(s_1),\tau(s_2))
    \end{align}
Now consider a given program with $n$ consecutive computational sections $s_1$, $s_2$, $\cdots$, $s_n$ (Figure \ref{fig:basic_dag} displays an example). We consider the following notations, where $1\leq i\leq j\leq n$:
\begin{itemize}
    \item $\sigma(i,j)$: set of sections $\{s_i$, $s_{i+1}$, $\cdots$ $s_j\}$.
    \item $\tau(i,j)$: execution time of $\sigma(i,j)$.
    \item $\pi(i,j)$: number of threads allocated to executed $\sigma(i,j)$.
\end{itemize}
We assume that $\sigma(i,j)$ is always executed following the relative order of its sections, {\em individually} or {\em block-wise}, {\em sequentially} or {\em in parallel}. For instance, considering Figure \ref{fig:basic_dag}, the following scheduling $s_1\rightarrow\{s_2\parallel s_3\}\rightarrow s_4\rightarrow s_5$ means: $s_1$ is launched first and executed until completion, followed by $s_2$ and $s_3$ in parallel, then $s_4$, and finally $s_5$. 
We could also consider $\{\{s_1\rightarrow s_2\}\parallel \{s_3\rightarrow s_4\}\}\rightarrow s_5$.

An execution schedule is unambiguously determined by a regular expression defined over the alphabet $\Sigma = \{\mathbb{N}, \{, \}, \rightarrow, \parallel\}$. Given $n$ sections, the set $E$ of scheduling regular expressions is defined as follows:\vspace{0.25cm}
\begin{tabular}{lllll}
    &$\bullet$& $\{1,2,\cdots,n \} \in E$ & &  \\
    &$\bullet$& $a\in E$&$\implies$&$\{a\} \in E$\\
    &$\bullet$& $a,b\in E$&$\implies$&$a\rightarrow b \in E$\\
    &$\bullet$& $a,b\in E$&$\implies$&$a\parallel b \in E$\\
\end{tabular}\vspace{0.25cm}\\

The objective of our scheduling algorithm is to seek an efficient execution schedule provided by the regular expression of its characterization. 

Alongside the execution schedule, we must specify the number of threads assigned to each section. Once the thread count is specified at the section level, the count for a group of sections can be derived using the following recursive relations:
    \begin{align}
         \pi(s) &= \textit{the number of threads assigned to $s$} \\
         \pi(t_1\rightarrow t_2) &=   max(\pi(t_1),\pi(t_2))\\
         \pi(t_1\parallel t_2) &=  \pi(t_1)+\pi(t_2)
    \end{align}
Henceforth, our regular expression for the execution schedule must also specify the number of threads allocated to each (block) section. For example: $(\{(\{(s_1,4)\rightarrow (s_2,5)\},5)\parallel (\{(s_3,4)\rightarrow (s_4,2)\},4)\},9)\rightarrow (s_5,8)$. Given a thread-count budget $p$, our previous specification for the set $E$ is extended accordingly to the set $F$, defined as $F = E \times \{1, 2, \dots, p\}$.
\begin{rmk}
We assume that each section scales linearly up to its thread-count threshold, meaning its parallel execution time for any thread allocation up to this limit equals its sequential execution time divided by the number of assigned threads. In addition, our scheduling strategy treats each section's threshold as an upper bound on the number of threads it can be allocated.
\end{rmk}
Based on this remark, we complete the specification of $\tau$ at the level of a single section by the following formula
\begin{equation}\label{tau_3}  
    \tau(s)=\frac{seq\_time(s)}{nb\_threads}.
\end{equation}
Thus, the execution time of a given execution schedule is estimated using $\tau$ as specified by equations (\ref{tau_1}), (\ref{tau_2}), and (\ref{tau_3}).

Consider a program consisting of $n$ consecutive computational sections $s_1, s_2, \dots, s_n$, whose dependence structure is represented by an $n \times n$ upper-triangular table $D = (d_{ij})_{1 \leq i \leq j \leq n}$, where $d_{ij} = 1$ if $s_i$ must complete before $s_j$ begins, and $d_{ij} = 0$ otherwise. For simplicity, we will consider a full $n\times n$ binary matrix and consider only the upper-triangular part. Our objective is to find an execution schedule that minimizes the overall time-to-completion on $n_c$ CPU cores (i.e., $n_c$ threads assuming one-to-one thread-to-core binding). Our methodology takes as a starting point the optimal thread-count threshold for each section $s_i$, denoted by $c_i$ ($c_i \leq n_c$), which can either be obtained through preliminary profiling or supplied directly as input. We now present our dynamic programming approach to solving this scheduling problem. Table \ref{tab:shed_pb} provides a summarized statement of the problem. 
\begin{table}[ht]
    \centering
        \caption{Scheduling Problem}
    \label{tab:shed_pb}
    \begin{tabular}{cl}
         {\bf Input}& \\
         &$\bullet$ $n_s$: number of sections \\
         &$\bullet$ $D = (d_{ij})$: dependence matrix $\in \{0,1\}^{n\times n}$ \\
         &$\bullet$ $n_c$: number of threads (= \#CPU-cores) \\
         &$\bullet$ $C=(c_1,\cdots,c_n)$: thread-count thresholds  of the sections\\
         &$\bullet$ $T=(t_1,\cdots,t_n)$: sequential timings of the sections\\
         {\bf Output}& \\
          &$\bullet$ $S$: A regular expression of the execution schedule $\in F$.\\
    \end{tabular}
\end{table}

\section{Solving the scheduling problem}\label{solving}
\subsection{Description of our algorithm}
Based on the scheduling problem formulation summarized in Table~\ref{tab:shed_pb}, we detail our dynamic programming approach in Algorithm~\ref{alg_sched}, where $D$, $C$, $T$ and $P$ are assumed to be global variables.
\begin{algorithm}
\caption{Dynamic Programming Scheduling Algorithm}\label{alg_sched}
\begin{algorithmic}[1]
\State \textbf{Procedure} \text{Sect\_dep}($i$, $k$, $j$)
\State \Comment{$1$ if $\sigma(i,k)\rightarrow \sigma(k,j)$ and $0$ otherwise}
\For {$a = i$ to $k$}
\For {$b = k+1$ to $j$}
 \If{$d_{ab}$}
  \State return 1 \Comment{One dependence found}
\EndIf
\EndFor
\EndFor
 \State return 0  \Comment{Any dependence found}
\State \textbf{End Procedure}
\State 
\State \textbf{Procedure} [$t_{par}$, $p$, $shed_{op}$] = \text{DPsched}($i$, $j$, $n$)
\State \Comment{Optimal parallel (time, \#threads, schedule) of $\sigma(i,j)$} \State \Comment{using up to $n$ threads}
\If{($i=j$)}
 \State $p=\min(n,c_i)$  \Comment{thread-count threshold bound}
 \State $t_{par}={t_i}/{p}$  \Comment{linear scaling hypothesis}
 \State return [$t_{par}$, $p$, ``($s_i$,"+$p$+``)"]
\Else
 \State $t_{par}=+\infty$
\For {$k = i$ to $j-1$}
 \If{\text{Sect\_dep}($i$, $k$, $j$)} \Comment{Only {\em sequential}}
  \State [$a$, $p_a$, $s_a]=\text{DPsched}(i, k, n)$
  \State [$b$, $p_b$,  $s_b]=\text{DPsched}(k+1, j, n)$;  
  \If{($a+b<t_{par}$)}
    \State $t_{par}=a+b$
    \State $p=max(p_a,p_b)$
    \State $s=s_a$+``$\rightarrow$"+$s_b$
  \EndIf
\Else  \Comment{We can check {\em parallel} and {\em sequential}}
\State  \Comment{First check with {\em parallel}}
 \For {$m = 1$ to $n-1$}
   \State [$a$, $p_a$, $s_a]=\text{DPsched}(i, k, m)$
  \State [$b$, $p_b$,  $s_b]=\text{DPsched}(k+1, j, n-m)$; 
   \If{($max(a,b)<t_{par}$)}
   \State $t_{par}=max(a,b)$
   \State $p=p_a+p_b$
  \State $s=s_a$+``$\parallel$"+$s_b$
  \EndIf
 \EndFor
\State  \Comment{Now check with {\em sequential}}
   \State [$a$, $p_a$, $s_a]=\text{DPsched}(i, k, n)$
  \State [$b$, $p_b$,  $s_b]=\text{DPsched}(k+1, j, n)$;  
   \If{($a+b<t_{par}$)}
   \State $t_{par}=a+b$
   \State $p=max(p_a,p_b)$
   \State $s=s_a$+``$\rightarrow$"+$s_b$
  \EndIf
\EndIf
\EndFor
 \State return [$t_{par}$, $p$, ``(\{"+$s$+``\},"+$p$+``)"]
\EndIf
\State \textbf{End Procedure}
\end{algorithmic}
\end{algorithm}
If per-section thread counts are not needed, one can simply omit the corresponding syntactic elements ($p$ and the enclosing parentheses) from the outputs (lines $19$ and $52$).
\subsection{Evaluation of our algorithm}
\begin{figure}[htbp]
    \centering
    \includegraphics[width=0.85\linewidth]{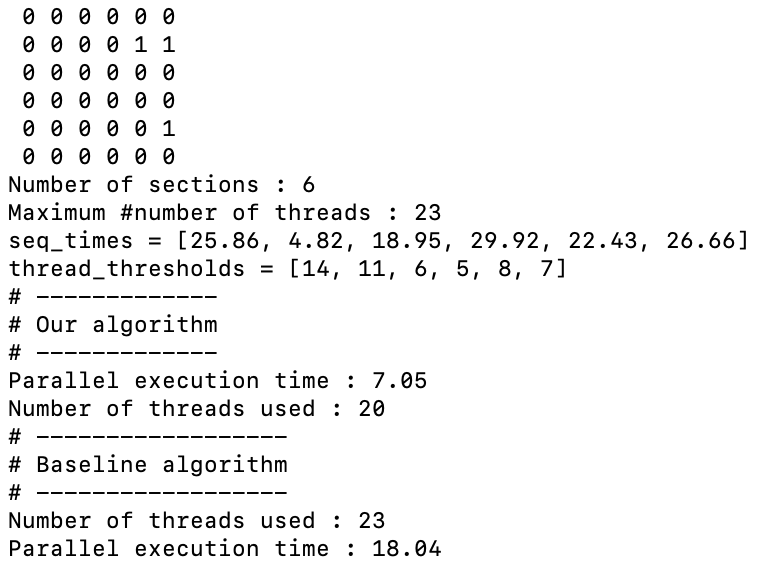}
    --------------------------------------------------------------
    \includegraphics[width=0.85\linewidth]{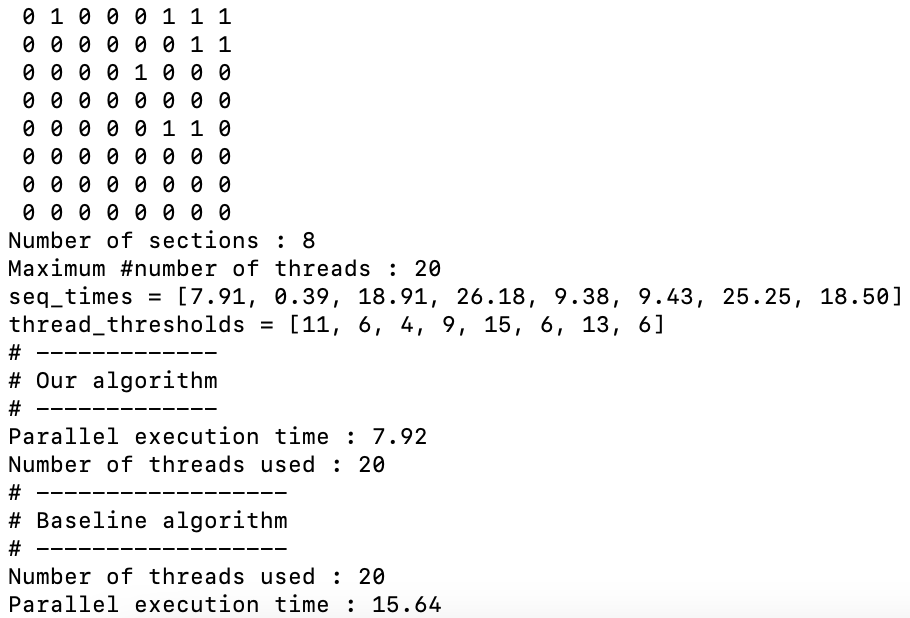}
     --------------------------------------------------------------
    \includegraphics[width=0.85\linewidth]{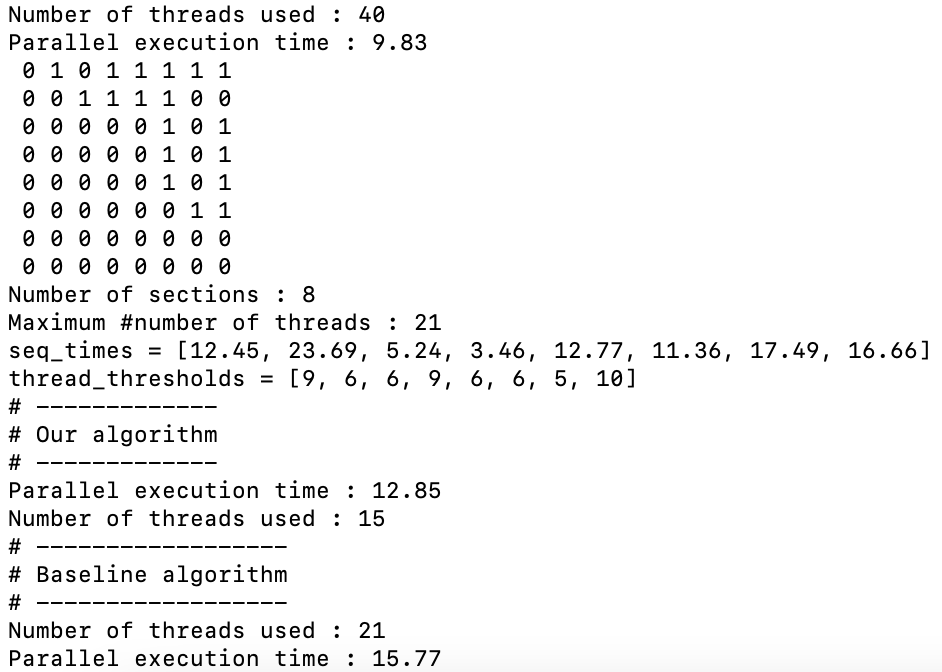}
     --------------------------------------------------------------
    \includegraphics[width=0.85\linewidth]{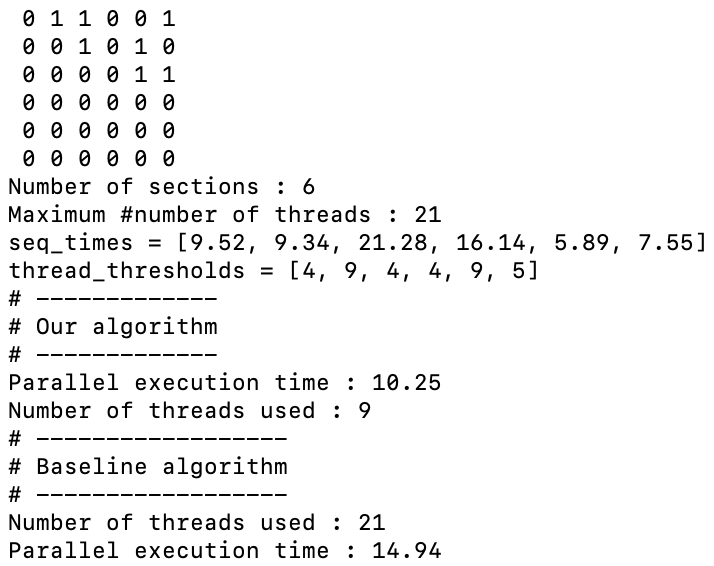}
    \caption{Addition experimental results}
    \label{fig:moreexpresults}
\end{figure}

We evaluate our scheduling algorithm, implemented in Python (see Figure~\ref{fig:pythoncode} in the appendix),  against a baseline that runs sections sequentially, each parallelized using the full thread budget $p$. Assuming performance plateaus beyond the thread threshold $q$, the baseline parallel execution time $t_p$ for a section with sequential time $t_s$ is modeled as:
\begin{equation}
t_p = \frac{t_s}{\min(p,q)}.
\end{equation}
{\bf Scenario 1:}
\begin{Verbatim}[fontsize=\footnotesize]
# 4 sections : S1, S2, S3, S4
seq_times = [10.0, 20.0, 15.0, 5.0]
thead-count_thresholds = [2, 4, 2, 1]
section_names = ["S1", "S2", "S3", "S4"]
# Dependence Matrix:
D = [
     [0, 1, 0, 0],# S1->S2
     [0, 0, 0, 0],# S2
     [0, 0, 0, 1],# S3->S4
     [0, 0, 0, 0],# S4
    ]
max_threads = 8

# Our algorithm
Scheduling : 
({({(S1,2)->(S2,3)},3)||({(S3,2)->(S4,1)},2)},5)
Number of threads used : 5
Parallel execution time : 12.50

# Baseline algorithm
Scheduling : 
(S1,2)->(S2,4)->(S3,2)->(S4,1)
Number of threads used : 8
Parallel execution time : 22.50
\end{Verbatim}
\vspace{0.5cm}
{\bf Scenario 2:} (Figure \ref{fig:basic_dag})
\begin{Verbatim}[fontsize=\footnotesize]
# 4 sections : S1, S2, S3, S4, S5
seq_times = [10.0, 20.0, 15.0, 5.0, 18]
thread-count_thresholds = [8, 4, 2, 6, 4]
section_names = ["S1", "S2", "S3", "S4", "S5"]
# Dependence Matrix 
D = [
     [0, 1, 0, 1, 1], #S1->S2; S1->S4;  S1->S5;
     [0, 0, 0, 1, 0], #S2->S3
     [0, 0, 0, 1, 1], #S3->S4; S3->S5
     [0, 0, 0, 0, 0], #S4
     [0, 0, 0, 0, 0], #S5
    ]
max_threads = 20

# Our algorithm
Scheduling : 
({({({(S1,4)->(S2,4)},4)||(S3,2)},6)
                       ->({(S4,2)||(S5,4)},6)},6)
Number of threads used : 6
Parallel execution time : 12.00

# Baseline algorithm
Scheduling : 
(S1,2)->(S2,4)->(S3,2)->(S4,1)->(S5,1)
Number of threads used : 20
Parallel execution time : 19.08
\end{Verbatim}
We realize that for this second scenario, the execution schedule suggested by our algorithm is $\{\{s_1\rightarrow s_2\}\parallel s_3\}\rightarrow\{ s_4\parallel s_5\}$, different from the scenarios we had considered. Figure \ref{fig:moreexpresults} provides additional experimental results along with the necessary data for reproducibility.

\subsection{Analysis and comments}\label{analysis}
Several observations can be drawn regarding our scheduling approach and algorithm:
\begin{enumerate}
\item The number of available or potential threads is treated as a budget, and utilizing the \emph{entire amount does not guarantee optimal efficiency}. Our algorithm determines the precise {\em number of threads required to achieve peak performance}. This judicious use of resources, without compromising execution time, allows other tasks to run concurrently on the same server.
\item Accounting for thread-count thresholds provides a {\em bottom-up} and {\em scalability-aware} approach that ensures work-efficient macro-schedules.
\item While $\tau(s_1$$\rightarrow$$s_2)$ = $\tau(s_1)$ + $\tau(s_2)$ and $\tau(s_1$$\parallel$$s_2) = \max(\tau(s_1), \tau(s_2))$ are standard and fundamentally relevant simplifications in parallel complexity analysis, \emph{parallelization and concurrent-execution overheads remain a practical reality}, particularly on shared-memory processors, where memory contention and bus saturation can degrade the co-execution of two sections.
\item Because we consider both the \emph{sequential execution time} and the \emph{thread threshold} of each section, we recommend starting with each section's \emph{best parallel implementation} (treated as a black box in our approach). Doing so \emph{potentially raises the thread-count threshold}, thereby expanding the search space for a better global parallel schedule.
\item Our algorithm operates on the sequence $s_1, s_2, \dots, s_n$ of the sections as they appear in the program. However, any other sequence $s_{\sigma(1)}, s_{\sigma(2)}, \dots, s_{\sigma(n)}$, where $\sigma$ is a permutation of $\{1, 2, \dots, n\}$, that respects computational dependencies, can serve as the reference configuration for the computation.
\item We could further expand the search space of our algorithm by considering these permutations. A straightforward way to do this is to iterate over all valid permutations $\sigma$ and apply our procedure to each configuration $s_{\sigma(1)}, s_{\sigma(2)}, \dots, s_{\sigma(n)}$. This would yield an additional output, $\sigma_{\mathrm{opt}}$, indicating how the programmer should reorder the computational sections in the program. We leave this extension for future work.
\item Our scheduling pattern can be implemented either via explicit multithreaded programming libraries such as \emph{Pthreads} or via directive-based alternatives such as \emph{OpenMP}.
\end{enumerate}
\section{Practical implementation details}\label{implementation}
\subsection{Applying our scheduling pattern on a given program}
We now describe how to apply our execution schedule to a given shared-memory parallel program. Note that there are two common ways to implement thread parallelism: spawning threads \emph{on demand} (whenever needed), or maintaining a \emph{pool of active threads} from which workers are selected. The latter avoids the overhead of repeated thread creation. For the sake of simplicity, we describe the implementation based on the first option. Consequently, the only thread counts that are actually needed are those at the section level. For a macro-section (a \emph{parallel region} in OpenMP), dynamically created threads are used solely to launch the inner tasks.
\subsection{Using OpenMP}
We start with basic cases, assuming {\tt \footnotesize omp\_set\_nested(1);} to enable nested parallelism.\\
$\bullet$ $(s,p)$: handled by a single thread
\begin{Verbatim}[fontsize=\footnotesize]
#pragma omp section
{ run_s(p); }
\end{Verbatim}
where {\tt \footnotesize run\_s(p);} corresponds to a parallel execution of $s()$ using $p$ threads, which can be achieved using a directive-based construct such as {\tt \footnotesize \#pragma omp parallel for} (predeced by {\tt \footnotesize \#pragma omp parallel num\_threads(p))} or a custom parallel implementation (e.g., using \emph{Pthreads}) invoked directly via \texttt{\footnotesize run\_s(p)}.\\
$\bullet$ $(s1,p1)\rightarrow (s2,p2)$:  handled by a single thread
\begin{Verbatim}[fontsize=\footnotesize]
#pragma omp parallel sections num_threads(1)
{
  #pragma omp section
  { run_s1(p1); }
  #pragma omp section
  { run_s2(p2); }
} 
\end{Verbatim}
$\bullet$ $(s1,p1)\parallel (s1,p1)$:  handled by two threads
\begin{Verbatim}[fontsize=\footnotesize]
    #pragma omp parallel sections num_threads(2)
    {
      #pragma omp section
      { run_s1(p1); }
      #pragma omp section
      { run_s2(p2); }
    } 
\end{Verbatim}
Applying these rules recursively to a given scheduling pattern yields the final implementation. Two illustrative examples follow:\\
\textbf{Example 1:} $\{(s_1,p_1)\parallel (s_2,p_2)\}\rightarrow \{(s_3,p_3)\parallel (s_4,p_4)\}$
\begin{Verbatim}[fontsize=\footnotesize]
#pragma omp parallel sections num_threads(1)
{
    #pragma omp parallel sections num_threads(2)
    {
        #pragma omp section
        { run_s1(p1); }
        #pragma omp section
        { run_s2(p2); }
    }
    #pragma omp parallel sections num_threads(2)
    {
        #pragma omp section
        { run_s3(p3); }
        #pragma omp section
        { run_s4(p4);}
    }
}
\end{Verbatim}
\vspace{0.5cm}
\textbf{Example 2:} $\{(s_1,p_1)\rightarrow (s_2,p_2)\}\parallel \{(s_3,p_3)\rightarrow (s_4,p_4)\}$
\begin{Verbatim}[fontsize=\footnotesize]
#pragma omp parallel sections num_threads(2)
{
    #pragma omp parallel sections num_threads(1)
    {
        #pragma omp section
        { run_s1(p1); }
        #pragma omp section
        { run_s2(p2); }
    }
    #pragma omp parallel sections num_threads(1)
    {
        #pragma omp section
        { run_s3(p3); }
        #pragma omp section
        { run_s4(p4);}
    }
}
\end{Verbatim}
Note that this transformation can be readily implemented as a source-to-source compilation pass~\cite{harel, barthou2012qiral, electronics11050809}. As noted earlier, our parallel schedule can also be implemented using a persistent pool of active threads, removing implicit synchronization barriers via the \texttt{nowait} clause. We leave both extensions for future work.  
\subsection{Using Pthreads}
Although \emph{Pthreads} requires a manual parallel implementation—and is therefore more laborious—it offers greater flexibility for explicit thread management (allocation and migration), even at runtime. This can be particularly useful for NUMA-aware design, for instance. We now describe the principles:
\begin{itemize}
    \item $(s,p)$: \texttt{\footnotesize run\_s(p)} is a custom \emph{Pthreads} implementation of $s()$ using $p$ threads (with global synchronization across those $p$ threads), launched via a single thread using \texttt{\footnotesize pthread\_create(\dots, run\_s, \dots)}.
    \item $(s_1,p_1)\rightarrow (s_2,p_2)$: $(s_1,p_1)$ and $(s_2,p_2)$ are implemented as described above, and the sequential dependence $\rightarrow$ is enforced by a synchronization barrier via \texttt{\footnotesize pthread\_join()} on the thread that launched \texttt{\footnotesize run\_s1(p1)}.
    \item $(s_1,p_1)\parallel (s_2,p_2)$: same as above, but without the synchronization barrier.
    \item Any other scheduling pattern is processed recursively according to the rules above.
\end{itemize}
\section{Conclusion}\label{conclusion}

\medskip
\printbibliography
\appendix
\begin{figure*}[ht]
    \centering
    \includegraphics[width=0.75\linewidth]{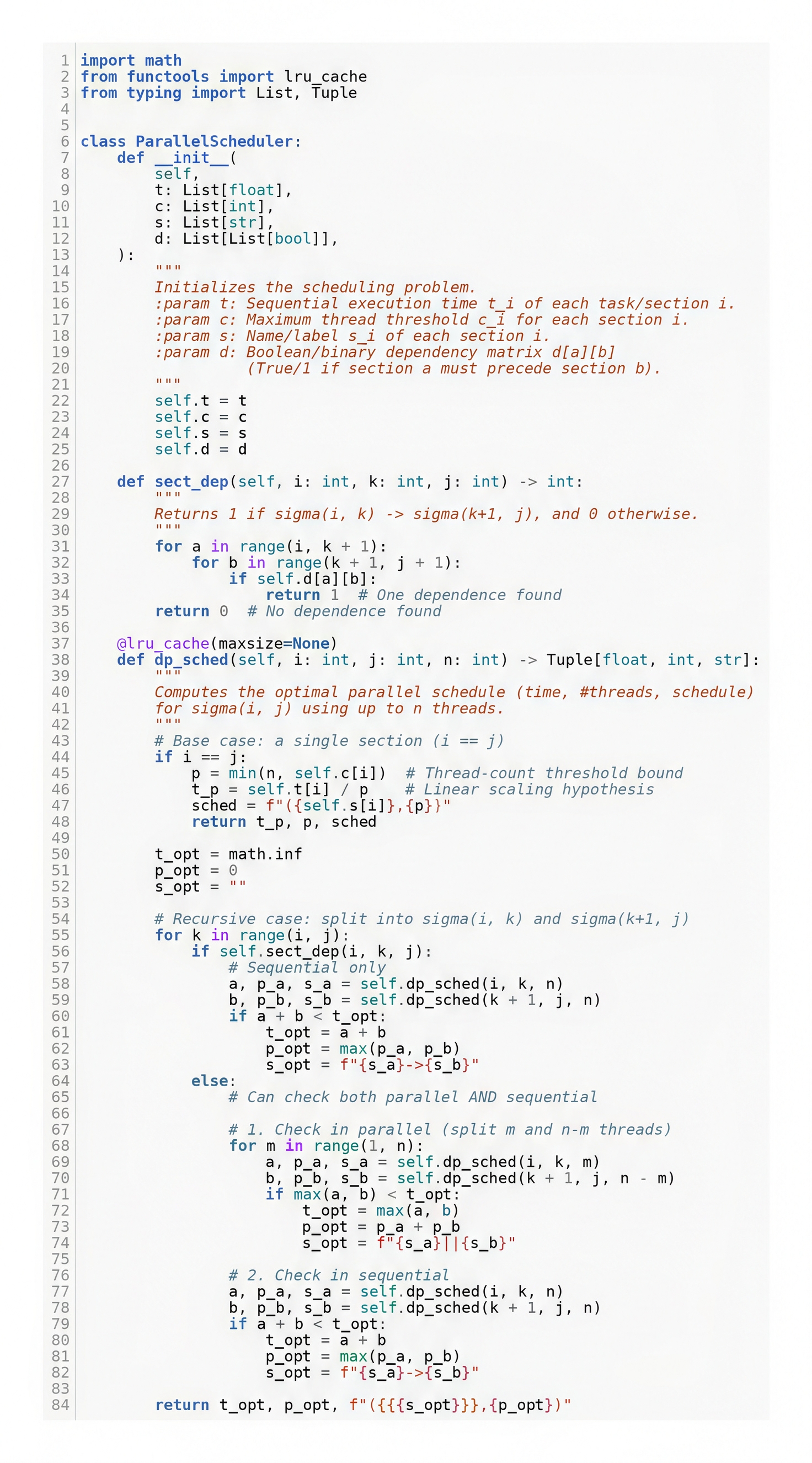}
    \vspace{-1cm}
    \caption{Python code of our scheduling procedure}
    \label{fig:pythoncode}
\end{figure*}
\end{document}